\documentclass[
 amsmath,amssymb,
 aps, prl, twocolumn, superscriptaddress,citeautoscript
]{revtex4-2}

\usepackage{mathtools}
\usepackage{amsmath,amssymb}
\usepackage{graphics,graphicx,color,calc}
\usepackage{xcolor}
\usepackage{dcolumn}
\usepackage[english]{babel}
\usepackage{mathrsfs}
\usepackage[mathcal]{eucal}
\usepackage{bm}
\usepackage{lipsum}
\usepackage{xr}
\usepackage{stackengine}
\usepackage{soul}
\usepackage{hyperref}
\usepackage{bookmark}

\usepackage{xcolor}
\newlength\raisedepth
\def\[{\left[}
\def\]{\right]}
\def\({\left(}
\def\){\right)}

\newcommand{\rri}
{\affiliation{Soft Condensed Matter Group, Raman Research Institute, Bengaluru 560080, Karnataka, India}}
\newcommand{\UGA}
{\affiliation{Universit\'e Grenoble Alpes, CNRS, LIPhy, 38000 Grenoble, France}}
\newcommand{\iiser}
{\affiliation{Indian Institute of Science Education and Research, Bhopal 462066, Madhya Pradesh, India}}

\begin{document}

\title{Kovacs memory without a peak in colloidal glass}
\author{Maitri Mandal}
 \rri
 \author{Pappu Acharya}
 \UGA
\author{Maneesa Chakraborty}
 \rri \iiser
\author{Rituparno Mandal}
 \rri
\author{Sayantan Majumdar}
 \rri

\begin{abstract}

{Kovacs memory, the ability of a system to remember the duration of an applied perturbation, is reflected in a characteristic peak in a conventional two-step protocol where the perturbations are applied in the opposite direction. Here, combining experiments, simulations and Linear Response Theory (LRT), we develop a method to reveal a similar memory effect when the perturbations act in the same direction showing no signature of a Kovacs-peak.
We observe a significantly smaller deviation from the LRT predictions when the perturbations are applied in the same-direction as opposed to the conventional protocol, particularly for larger strains and longer waiting times. 
Our simulations rationalize the difference in response between the protocols by probing the changes in average contact number between the particles. 
This study suggests that the directionality of multi-step perturbations plays a crucial role in the structural evolution and memory formation of colloidal glasses.}

\end{abstract}

\maketitle


\section{Introduction}

Disordered materials such as silica-glass, polymer melt, colloidal suspensions, and granular assemblies often exhibit complex history-dependent behavior or memory effects~\cite{Keim_2019,Nagel_JCP_2023,Paulsen_2025}. Unlike crystalline systems, the dynamics of such disordered assemblies are governed by rugged energy landscapes containing a large number of metastable states separated by energy barriers~\cite{Stillinger_Science_1995,Liu_Nature_1998,Sastry_Nature_1998,Debenedetti_Nature_2001,Trappe_Nature_2001}. As a result, these systems typically relax very slowly and remain out of equilibrium for extended periods of time. Consequently, their response to an external perturbation may depend not only on the most recently applied perturbation but also on the system's evolution under the earlier perturbations. Prominent examples of such history dependence or memory effect include the memory of preparation protocols~\cite{Kob_PRL_1997,Jonason_PRL_1998,Dupuis_PRB_2001}, memory of an amplitude~\cite{Keim_PRL_2011,Fiocco_PRL_2014,Adhikari_EuroPhy_2018,Mukherji_PRL_2019,keim_SciAdv_2022,chattopadhyay_JCP_2022,Lindeman_SciAdv_2025,Mungan_PRL_2025,Maitri_2025}, memory of direction~\cite{Paulsen_2025,Toiya_PRL_2004} etc. to name a few.

A particularly striking example of the memory of duration in out-of-equilibrium systems is the Kovacs memory effect, first observed in polymer glasses~\cite{Kovacs_1963}.
The Kovacs effect is generally understood as arising from a broad spectrum of relaxation times, with different relaxation modes evolving differently following a perturbation~\cite{Lahini_PRL_2017,Murphy_PRL_2020}.
Under multi-step perturbations, the resulting interplay between these modes leads to a transient non-monotonic response, commonly referred to as the Kovacs hump or Kovacs peak. Such memory effects have since been observed in a wide range of systems including spin glasses~\cite{Berthier_PRB_2002,Arenzon_2004}, metallic glasses~\cite{Qiu_2022,Yu_NatCom_2023,Xing_2026}, granular materials~\cite{Murphy_PRL_2020,Reyes_2026}, and colloidal suspensions~\cite{Maitri_SoftMatter_2025,Groh_NJP_2025}, bio-polymer network~\cite{Ghadai_2025}, as well as in many other complex systems~\cite{Mossa_PRL_2004,Prados_PRL_2014,Kursten_PRL_2017,Dillavou_PRL_2018,He_2019,Morgan_PRL_2020}, highlighting their broad relevance in out-of-equilibrium materials.

\begin{figure}[t]

 \includegraphics[height=6.16cm]{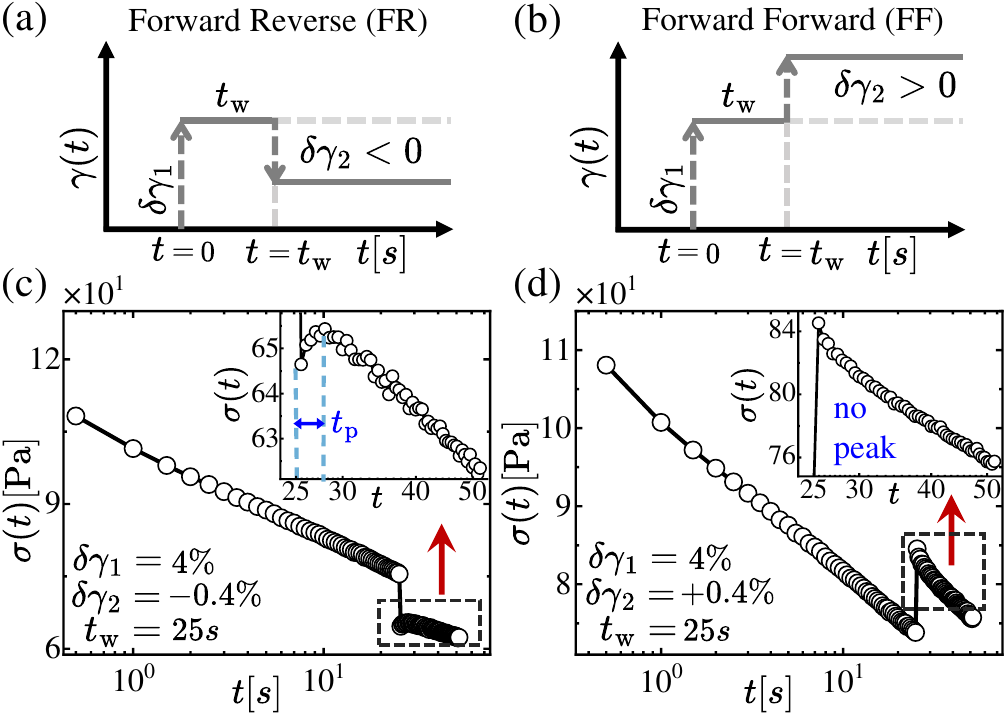}
 \centering
 \caption{(a), (b) Show the schematics of the two-step perturbation protocols. Following the first-step strain $\delta\gamma_1$, we apply a second step $\delta\gamma_2$ after a waiting time $t_\mathrm{w}$, either (a) in the opposing direction (FR) or, (b) in the same direction (FF). (c), (d) Depict the shear stress responses of the FR and FF protocols, respectively. The insets in (c) and (d) display the responses only for $t \geq t_\mathrm{w}$.
}
 \label{fgr:two_step}
\end{figure}

In the conventional Kovacs protocol, the system is subjected to a sequence of perturbations applied in directions opposite to each other: first the system evolves under a perturbation in the forward direction, then after a certain waiting time $t_\mathrm{w}$, a second perturbation is applied in the reverse direction. This forward reverse protocol (FR) [see Fig.~\ref{fgr:two_step}(a)] produces a non-monotonic response following the second step. Recent studies have further shown that the position of the peak in this non-monotonic response varies linearly with the waiting time at the first step, thereby carrying information about the duration of the prior evolution~\cite{Lahini_PRL_2017,Murphy_PRL_2020,Reyes_2026,Mandal_PRR_2021}.
On the other hand, if the second perturbation is also applied in the forward direction, denoted as forward forward protocol (FF) [see Fig.~\ref{fgr:two_step}(b)], the response following the second step becomes monotonic and does not exhibit a Kovacs peak~\cite{Yu_NatCom_2023}. In such cases, how the memory of the waiting time at the first step can be retrieved remains unclear.

Interestingly, the non-monotonic behaviour observed in the conventional Kovacs protocol (FR) can be understood within the framework of linear response theory (LRT). In LRT, such non-monotonic evolution can be described as the linear superposition of the respective response functions due to individual step perturbations~\cite{Kubo_1957,Prados_2010,Plata_2017,Mandal_PRR_2021}. However, whether the LRT can be employed to reveal the underlying memory in the system for the FF protocol, showing no signature of Kovacs peak remains unclear.
Furthermore, in both experiments and simulations, the deviations from the LRT prediction have been reported for longer waiting times and larger strains, even when the perturbations remain well below the onset of yielding~\cite{Maitri_SoftMatter_2025}. This motivates us to examine the range of applicability of LRT and compare that for different perturbation protocols.

In this study, we combine experiments and simulations of a model colloidal glass to investigate these questions. Within the framework of LRT, we establish a method to retrieve the memory of a waiting time that can also be extended in the case of FF. We further quantify the deviation measured from the experiments and simulations from the LRT predictions for both the FR and FF. We find that in case of FR, such deviation is significantly larger compared to that obtained for FF. Our simulations further reveal a relatively larger change in the average contact number per particle in the forward reverse protocol than the forward forward one, rationalizing the degree of deviation for these protocols. 
Our results not only highlight the usefulness of LRT in retrieving Kovacs memory even in the absence of characteristic peaks, but can also provide useful insights regarding the direction dependent contact reorganizations well below the yield point.

\section{Results}

\subsection{Stress relaxation under FF \& FR protocols}
We use a dense aqueous suspension of PNIPAM [poly(N-isopropylacrylamide)] particles as a model colloidal glassy system. All rheological measurements are performed at room temperature ($25^{\circ}$C). A detailed description of the sample preparation and experimental setup is provided in the  Methods section. 
In Fig.~\ref{fgr:two_step}(a) and Fig.~\ref{fgr:two_step}(b), we illustrate the two-step perturbation protocols under shear deformation. After applying the first step strain $\delta\gamma_1$ at $t=0$ in the forward direction, the system is allowed to relax for a waiting time $t_\mathrm{w}$. At $t=t_\mathrm{w}$, a second step strain $\delta\gamma_2$ is imposed.  
In Fig.~\ref{fgr:two_step}(a), $\delta\gamma_2$ is in the reverse direction with respect to $\delta\gamma_1$, analogous to a conventional Kovacs-like protocol (FR). On the other hand, in Fig.~\ref{fgr:two_step}(b) we depict the FF protocol where $\delta\gamma_2$ is in the same direction as the first step. 

Representative time-dependent shear stress responses of FR and FF are shown in Fig.~\ref{fgr:two_step}(c) and Fig.~\ref{fgr:two_step}(d), respectively. 
In the case of FR, the stress evolution in the second interval is distinctly non-monotonic and exhibits a clear peak at $t=t_{\rm w}+ t_{\rm p}$ (see the inset of Fig.~\ref{fgr:two_step}(c)), consistent with previous studies~\cite{Mandal_PRR_2021, Maitri_SoftMatter_2025, Ghadai_2025}. 
In contrast, in the case of FF, we don't observe any Kovacs-like peak and the stress relaxes monotonically (see the inset of Fig.~\ref{fgr:two_step}(d)). 
We also have performed particle based simulations (see Methods for details) which supports our experimental observations of stress evolution under FR and FF protocols (see the SI Fig.~S1).  
As the stress relaxation in the case of FF is monotonic, it is not apriori clear whether any information of $t_\mathrm{w}$ can be retrieved for this protocol. We perform subsequent analysis to shed light on this aspect.
\\
\begin{figure*}[ht]
\includegraphics[height=8.8cm]{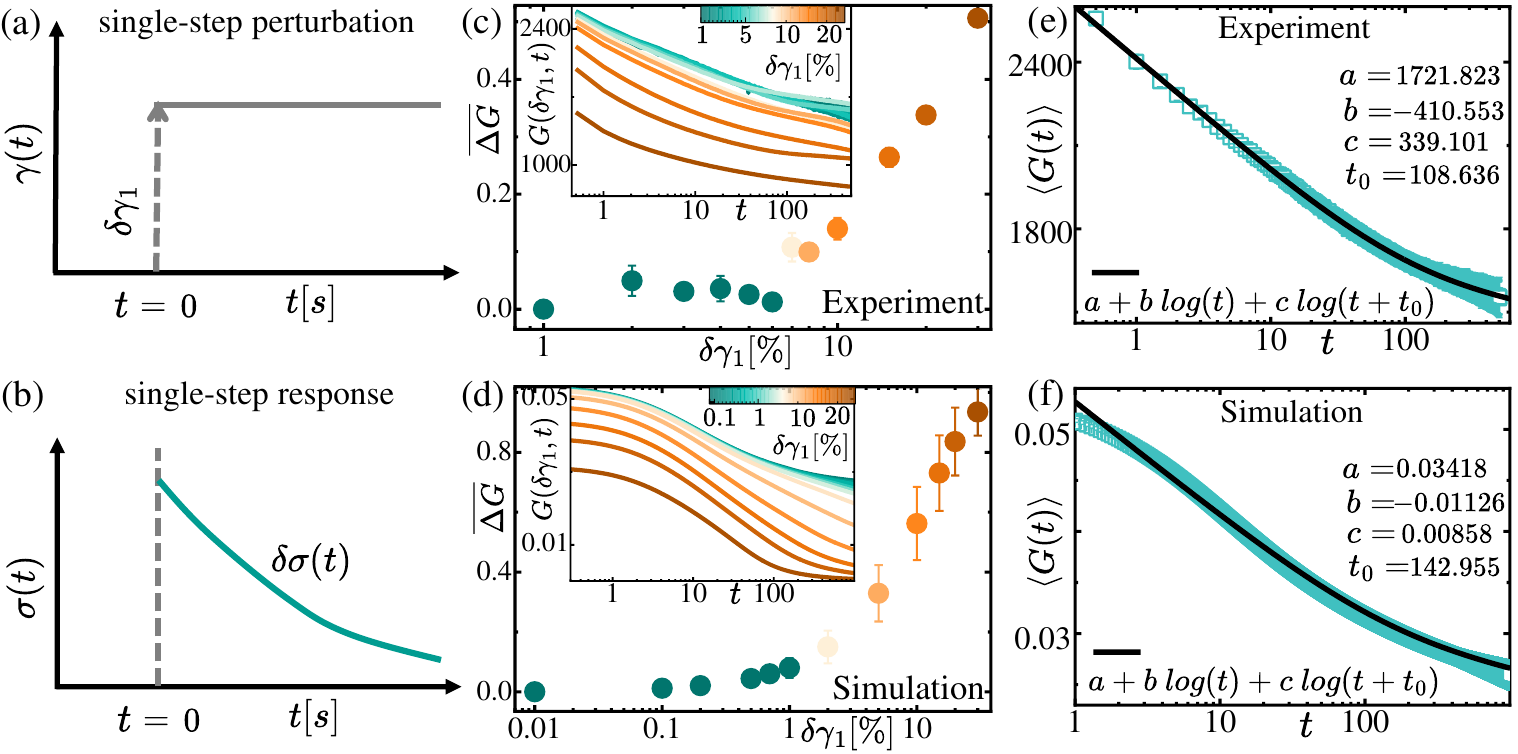}
 \centering
 \caption{(a), (b) Show schematics of a single-step perturbation $\delta\gamma_1$ and the corresponding stress response $\delta\sigma(t)$. Time-dependent shear modulus, $G(\delta\gamma_1,t)=\delta\sigma(t)/\delta\gamma_1$, for different $\delta\gamma_1$, is shown in the insets of panel (c) for experiments and (d) for simulations. The corresponding time-averaged difference in the modulus, $\overline{\Delta G}$ (defined in the main text), is shown as a function of $\delta\gamma_1$ in the main panels of (c) and (d). Beyond a certain value of $\delta\gamma_1$ ($\approx6\%$ for experiments and $\approx 1\%$ for simulations), a pronounced increase in $\overline{\Delta G}$ indicates the onset of non-linearity.  The error bars represent the standard deviation of $\overline{\Delta G}$.
 (e), (f) Average linear modulus, $\langle G(t)\rangle$ as a function of time is shown in (e) for experiments and (f) for simulations. 
 The solid line denotes a double-logarithmic fit of the form $a+ b \log(t)+ c \log(t+t_0)$ to the data. The error bars represent the standard deviation of $\langle G(t)\rangle$. The fitting parameters are listed inside the panels (e) and (f). 
 }
 \label{fgr:single_step_LRT}
\end{figure*}

\begin{figure*}
\includegraphics[height=9.3cm]{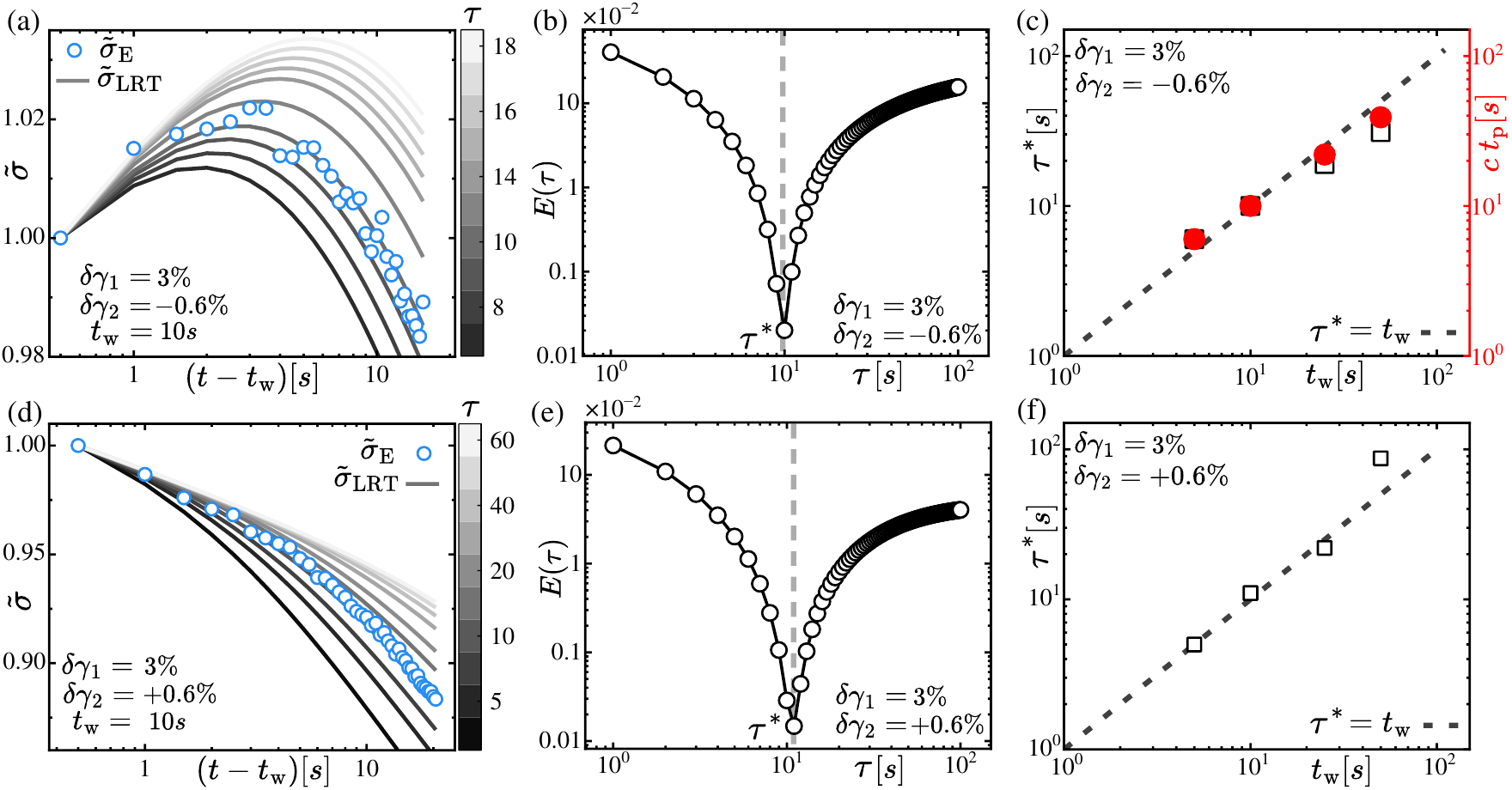}
 \centering
 \caption{\textbf{Top panel (FR protocol):} For $\delta\gamma_1=3\%$, $\delta\gamma_2=-0.6\%$, the normalized stress response from experiment $\tilde\sigma_{\mathrm{E}}$ (for $t_\mathrm{w}=10s$, blue circles), and from LRT prediction $\tilde\sigma_{\mathrm{LRT}}$ (for various $\tau$, grey lines) as a function of time are shown in (a). 
(b) The squared error between $\tilde\sigma_{\mathrm{E}}$ and $\tilde\sigma_{\mathrm{LRT}}$, $E(\tau)$ (defined in the main text), is
plotted as a function of $\tau$. $\tau^*$ denotes the location of the minimum of $E(\tau)$. (c) $\tau^*$ and the peak time $t_\mathrm{p}$ are plotted as a function of the waiting time $t_\mathrm{w}$. The black dashed line indicates $\tau^*=t_\mathrm{w}$.
\textbf{Bottom panel (FF protocol):} Analogous to panels (a)--(c), (d) shows the normalized stress responses $\tilde\sigma_{\mathrm{E}}$ and $\tilde\sigma_{\mathrm{LRT}}$ as a function of time, (e) the squared error $E(\tau)$ vs. $\tau$, and (f) $\tau^*$ as a function of the waiting time $t_\mathrm{w}$.
}
 \label{fgr:tw_prediction}
\end{figure*}
\begin{figure*}
\includegraphics[height=9.1cm]{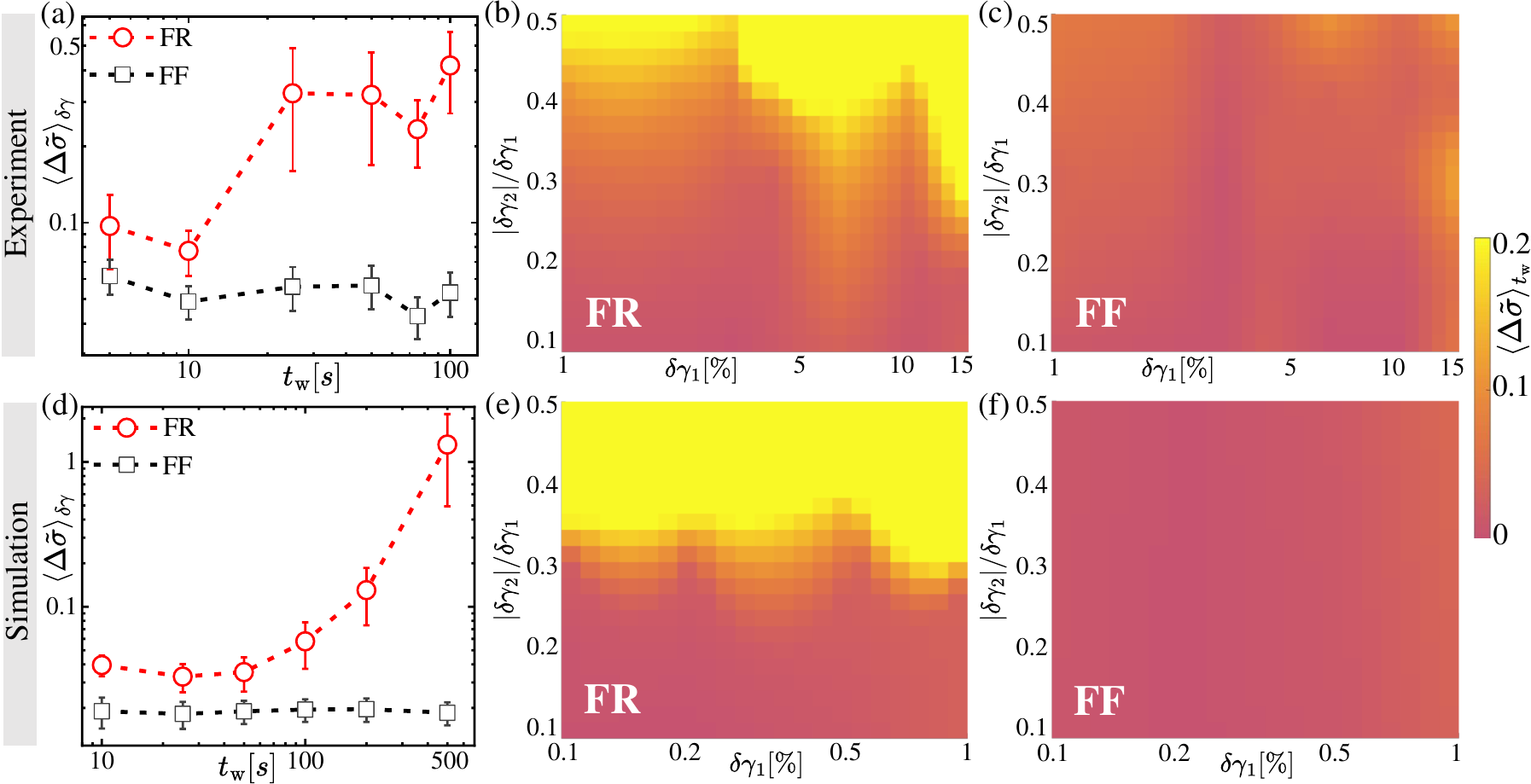}
 \centering
 \caption{\textbf{Top panel (Experiment):}
 (a) The strain averaged value of $\Delta\tilde\sigma$ ($\langle \Delta\tilde\sigma\rangle_{\delta\gamma}$) is plotted as a function of waiting time $t_\mathrm{w}$ for both FR and FF protocols. The error bars represent the standard error of $\langle \Delta\tilde\sigma\rangle_{\delta\gamma}$.
(b),(c) The waiting time averaged value of $\Delta\tilde\sigma$ ($\langle\Delta\tilde\sigma\rangle_{t_\mathrm{w}}$), is shown as a colormap in the deformation parameter space $\{|\delta\gamma_2|/\delta\gamma_1,\delta\gamma_1\}$ in (b) for FR and (c) for FF protocols. (a)--(c) are obtained from the experimental data.
\textbf{Bottom panel (Simulation):} Analogous to (a)--(c), the corresponding data obtained from simulations are presented in (d)--(f).
}
\label{fgr:response_assymetry}
\end{figure*}
\subsection{Response function from single-step relaxation}

Despite  complex relaxation dynamics, athermal glassy systems exhibit a finite deformation regime within which the temporal evolution remains linear with strain~\cite{Mandal_PRR_2021,Maitri_SoftMatter_2025}. 
To map out the linear response regime we apply a single step strain deformation $\delta \gamma_1=\gamma_1-\gamma_0$ and measure the corresponding stress response $\delta \sigma (t)=\sigma(t)-\sigma_0$ where $\gamma_0$ and $\sigma_0$ are the respective residual strain and stress in the system, if present. We then follow the stress evolution $\delta\sigma(t)$ for  different $\delta\gamma_1$ (see schematics in  Fig.~\ref{fgr:single_step_LRT}(a) and Fig.~\ref{fgr:single_step_LRT}(b)). 
We define the time dependent shear modulus $G(\delta \gamma_1, t)=\delta\sigma(t)/\delta\gamma_1$ for different  $\delta\gamma_1$ (see the insets of the Fig.~\ref{fgr:single_step_LRT}(c)  and Fig.~\ref{fgr:single_step_LRT}(d)). 
The difference in modulus, $\Delta G (t) = G(\delta\gamma_1,t)-G(0,t)$
represents the deviation from the linear response as a function of time. 
The time averaged difference in the modulus, $\overline {\Delta G}=\langle \Delta G (t)\rangle_t$, is plotted in Fig.~\ref{fgr:single_step_LRT}(c) and Fig.~\ref{fgr:single_step_LRT}(d) for experiments and simulations, respectively. The time average is done over the entire range shown in the respective figures.
$\langle\Delta G\rangle_t$ remains small up to $\delta\gamma_1\approx 6\%$ in the case of experiments and $\delta\gamma_1\approx 1\%$ for simulations, indicating the linear response regime of the systems.
Beyond these particular values of $\delta\gamma_1$, $\overline{\Delta G}$  increases significantly in both experiments and simulations marking the onset of nonlinearity.

In Fig.~\ref{fgr:single_step_LRT}(e) and Fig.~\ref{fgr:single_step_LRT}(f), we plot the average  modulus, $\langle G(\delta\gamma_1,t)\rangle \equiv \langle G(t)\rangle$ as a function of time, where the averaging is performed for different $\delta \gamma_1$ values lying in the linear regime. In both cases, the time evolution of $\langle G(t)\rangle$ is well described by a double-logarithmic function, $\chi(t)=a+b~log(t)+c~log(t+t_0)$, with the fitting parameters indicated in the respective figures. We use $\chi(t)$ as the response function for predicting the responses of the two-step protocols, which is described in detail in the next section.

\subsection{Decoding memory in the absence of a Kovacs peak }

Using the framework of Linear Response Theory (LRT), the stress evolution under two-step perturbations can be written in terms of the function $\chi(t)$ as,
\begin{equation*}
\sigma(t, \tau)_{\mathrm{LRT}}=\delta\gamma_1\chi(t)+\delta\gamma_2\chi(t-\tau)
\label{LRT}
\end{equation*} 
where $\delta \gamma_1$, $\delta \gamma_2$ are the values of first and second step perturbation, and $\tau$ is the waiting time. In Fig.~\ref{fgr:tw_prediction}(a), we show the normalized stress response from experiment, $\tilde\sigma_\mathrm{E}$ (blue circles) for a particular FR protocol with $\delta\gamma_1=3\%$, $\delta\gamma_2=-0.6\%$ and $t_\mathrm{w}=10 s$. In the same figure we also plot the normalized stress response from the LRT predictions, $\tilde\sigma_\mathrm{LRT}$ (grey lines) for the same $\delta\gamma_1$ and $\delta\gamma_2$ while varying the parameter $\tau$ between 1-$10^2$ s (for clarity only LRT predictions for a few $\tau$ are shown). In all cases, the stress responses are normalized by the respective stress values measured immediately after the second interval.

To quantify the agreement of the experimental data with the LRT prediction, we compute the squared error $E (\tau)$ between $\tilde\sigma_\mathrm{E}$ and $\tilde\sigma_\mathrm{LRT}$, defined as
\begin{equation*}
E(\tau)= \sum_t \left[ \tilde{\sigma}_E(t-t_\mathrm{w}) - \tilde{\sigma}_{\mathrm{LRT}}(t-\tau, \tau) \right]^2,
\end{equation*}
where the sum is performed over the temporal range available in the experiment. The resulting error as a function of $\tau$ is shown in Fig.~\ref{fgr:tw_prediction}(b), where a sharp minimum is observed near $\tau\approx t_\mathrm{w}$. The location of this minimum is denoted by $\tau^*$. 

As mentioned earlier, in FR, the system exhibits a non-monotonic response with a clear peak at $t=t_\mathrm{w}+t_\mathrm{p}$  (see the inset of the Fig.~\ref{fgr:two_step}(c)). Previous studies have shown that the peak time $t_\mathrm{p}$ encodes the information of the waiting time, $t_\mathrm{w}$, as $t_\mathrm{p}$ varies linearly with $t_\mathrm{w}$~\cite{Lahini_PRL_2017,Murphy_PRL_2020,Mandal_PRR_2021}. We also observe a linear variation of $t_\mathrm{p}$ with $t_\mathrm{w}$ (see red filled circles in  Fig.~\ref{fgr:tw_prediction}(c)). Now to see whether $\tau^*$ encodes similar information we analyze  the squared error, $E(\tau)$ for different $t_\mathrm{w}$. Surprisingly, we find that the position of the minimum, $\tau^*$, also exhibits a linear variation with $t_\mathrm{w}$ (see black open squares Fig.~\ref{fgr:tw_prediction}(c)). This demonstrates that the location of the minimum of $E(\tau)$ encodes the information of the waiting time $t_\mathrm{w}$ (similar to the position of the peak $t_\mathrm{p}$) in case of FR. Now the question is whether such a method can be used to extract information about the waiting time $t_\mathrm{w}$, in an experiment where no Kovacs peak exists ({\it{e.g.}} FF protocol).  

To test this, a similar analysis is performed for the FF protocol. The normalized stress responses at the second interval for $\delta\gamma_1=3\%$ and $\delta\gamma_2=+0.6\%$ are shown in  Fig.~\ref{fgr:tw_prediction}(d).
We find that even in FF case, the squared error exhibits a well-defined minimum at $\tau^* \approx 10s$, which matches well with the $t_{\rm w}$ for this particular FF protocol (see Fig.~\ref{fgr:tw_prediction}(e)). To check the generality of this result, we extract $\tau^*$ for FF protocols with varying $t_\mathrm{w}$. Fig.~\ref{fgr:tw_prediction}(f) shows that $\tau^*$ varies linearly with $t_\mathrm{w}$. This result demonstrates that despite the absence of a Kovacs peak, the waiting time $t_\mathrm{w}$ can still be quantitatively retrieved using LRT framework. A similar dependence of $\tau^*$ on $t_\mathrm{w}$ can also be observed for different parameters, $\delta\gamma_1$ and $\delta\gamma_2$ (see the SI Fig.~S2 for experimental data and Fig.~S3 for simulation data).

\subsection{Directional asymmetry and deviation from LRT}

In this section we examine the accuracy of LRT prediction for both FR and FF protocols for a range of parameters ($\delta \gamma_1, \delta \gamma_2$ and $t_{\rm w}$). For this, we define the mean absolute stress difference between the LRT prediction ($\tilde{\sigma}_\mathrm{LRT}$) and the data obtained from the experiments or simulations ($\tilde\sigma_\mathrm{E}$ or  $\tilde\sigma_\mathrm{S}$): 
$\Delta\tilde\sigma = \langle|\tilde\sigma-\tilde\sigma_\mathrm{LRT}|\rangle$. 
The mean is computed over the duration of the second interval.
The experimental data together with their corresponding LRT predictions are shown in the SI Fig.~S4, highlighting deviations between them in some cases. 
To simplify the analysis and provide a clearer physical picture, we calculate the average $\Delta\tilde\sigma$ over the deformation amplitudes, $\langle\Delta\tilde\sigma\rangle_{\delta\gamma}$ and over the waiting times, $\langle\Delta\tilde\sigma\rangle_{t_\mathrm{w}}$. 
The corresponding data before the averaging are shown in the SI Fig.~S5.
In Fig.~\ref{fgr:response_assymetry}(a), we show $\langle\Delta\tilde\sigma\rangle_{\delta\gamma}$ as a function of $t_\mathrm{w}$ for both FR and FF. 
$\langle\Delta\tilde\sigma\rangle_{t_\mathrm{w}}$ are represented as the colormaps in parameter space $ \{|\delta\gamma_2|/\delta\gamma_1,\delta\gamma_1\}$ in Fig.~\ref{fgr:response_assymetry}(b) (for FR) and in Fig.~\ref{fgr:response_assymetry}(c) (for FF).
In both cases, the deviation from the LRT prediction is consistently larger for the FR compared to the FF protocol. This difference becomes more pronounced for the larger values of deformations and waiting times.  
We also observe the similar behavior in case of simulations as shown in Fig.~\ref{fgr:response_assymetry}(d)--Fig.~\ref{fgr:response_assymetry}(f). 

\begin{figure*}
\includegraphics[height=5.2cm]{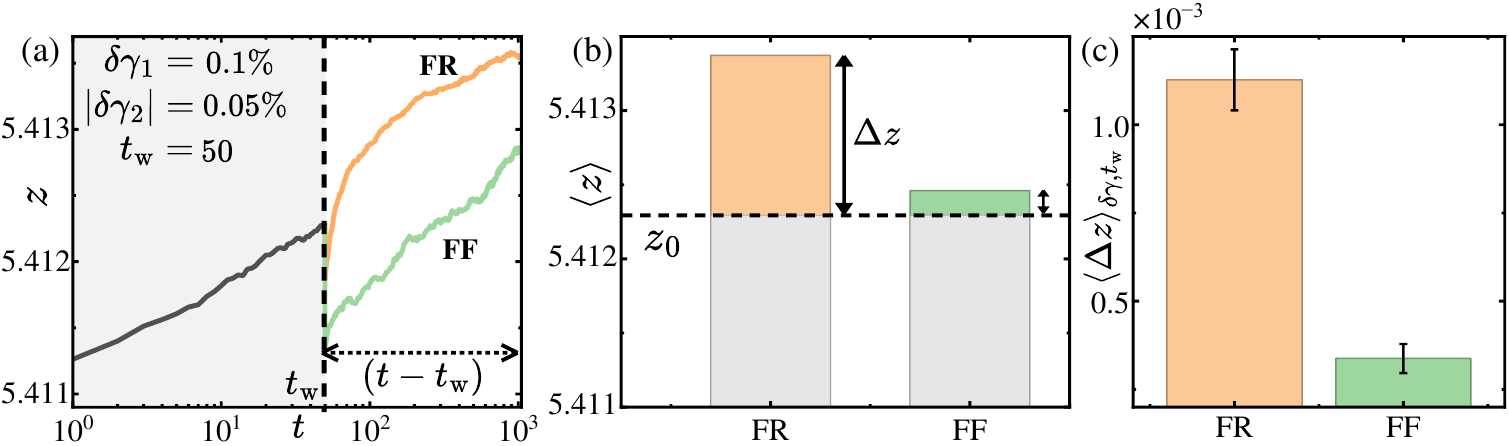}
 \centering
 \caption{(a) The representative temporal evolution of the average contact number per particle, $z$, obtained from FR and FF protocols for the parameters shown in the figure. The time-averaged values, $\langle z\rangle$, calculated after the application of the second step (see main text), are shown in panel (b) for both FR and FF protocols. The horizontal dashed line $\langle z\rangle=z_0$ indicates the average contact number per particle just before the application of second step.
 $\Delta z = |\langle z\rangle -z_0|$ measures the change in average contact number per particle due to the second step.
 (c) We show $\langle\Delta z\rangle_{\delta\gamma,t_\mathrm{w}}$, representing the values of $\Delta z$ averaged over the deformation amplitudes and waiting times, for both FR and FF protocols. Error bars represent the standard error of $\langle \Delta z\rangle_{\delta\gamma,t_\mathrm{w}}$.
  }
\label{fgr:avg_contact_no_change}
\end{figure*}

To further investigate the microscopic origin of this directional asymmetry, we examine the average contact number per particle, $z$, during FR and FF protocols in simulations. The representative evolutions of $z$ are shown in Fig.~\ref{fgr:avg_contact_no_change}(a). We define $z_0$ as the average contact number per particle just before the application of the second step perturbation. We also define $\langle z\rangle$ as the time-averaged contact number after the application of the second step (averaged over a window between $t_{\rm w}$ to $t_{\rm w}+1000s$). 
We find that the change in average contact number due to the second step $\Delta z = |\langle z\rangle -z_0|$
is larger for the FR protocol as compared to the FF protocol, as shown in Fig.~\ref{fgr:avg_contact_no_change}(b).
The change in contact number per particle averaged over various combinations of deformation amplitudes and waiting-times $\langle \Delta z\rangle_{\delta\gamma,t_\mathrm{w}}$ are shown in Fig.~\ref{fgr:avg_contact_no_change}(c) for both FR and FF protocols.
The larger change in $\langle \Delta z\rangle_{\delta\gamma,t_\mathrm{w}}$ for FR suggests a stronger rearrangement of the contact network after the second-step perturbation. This difference in the change in contact number can rationalize the larger deviation from the LRT prediction observed for FR protocol. 

\section{Summary \& Outlook}

In this work, we show that LRT provides a useful approach in retrieving the memory of the waiting time in a model colloidal glass subjected to a two-step shear protocol. Importantly, LRT can reveal this memory even for the FF protocol, where a conventional memory signature, such as the Kovacs peak, is absent. We observe that deviations from LRT prediction increase for larger deformation amplitudes and longer waiting times. However, such deviations are systematically larger for the FR as compared to the FF protocol, highlighting the importance of the relative direction of the two perturbations.  

Previous studies on granular packings~\cite{Slotterback_PRE_2012} and soft glassy systems~\cite{Mukherji_PRL_2019} reported that strain reversal can induce substantial reorganization of the contact network, leading to enhanced irreversible rearrangements. From our simulations, we find that the change in average contact number following the second perturbation is larger for FR than FF. This suggests that strain reversal drives the system further away from its initial configuration, leading to stronger contact-network reorganization and, consequently, larger deviations from LRT. This rationalizes the observed difference between FR and FF. Since contact-network rearrangements are difficult to quantify experimentally for highly packed three-dimensional systems, it would be interesting to explore how deviations from LRT provide indirect insight into these rearrangements. 

It is well known that Kovacs memory can be observed over a diverse class of materials, such as colloidal glasses, crumpled sheet, granular systems, and strain-stiffening biopolymer networks~\cite{Lahini_PRL_2017,Murphy_PRL_2020,Maitri_SoftMatter_2025,Ghadai_2025}, etc. Understanding how the FR and FF responses appear in these different classes and whether they provide insights about how microscopic rearrangements govern memory formation in a wide range of disordered systems, remain important directions for future research.

\section{Methods}

\subsection{Particle synthesis and characterization}

Poly(N-isopropylacrylamide) (PNIPAM) microgel particles were synthesized using a one-pot free radical polymerization method~\cite{Brijitta_2009}. The monomer N-isopropylacrylamide (NIPAM), the cross-linker N,N'-methylenebisacrylamide (MBA), and the initiator potassium persulfate (KPS) were obtained from Sigma-Aldrich and used without further purification.
Following synthesis, the microgel suspension was purified through multiple cycles of centrifugation, decantation, and redispersion in deionized water in order to remove unreacted monomers and other residual impurities. The purified particles were characterized using dynamic light scattering (DLS) to determine their hydrodynamic size in suspension. At $25^{\circ}$C, the particles exhibit a mean hydrodynamic diameter $d_h = 0.97 \pm 0.065 \, \mu\text{m}$. The particles display a volume phase transition (VPT) at approximately 33$^{\circ}$C.
After characterization, the particle suspension was dried in an oven and ground into a fine powder. The powder was subsequently stored for further sample preparation for rheological experiments.

\subsection{Sample preparation}
For the experiments, the dried PNIPAM particles were re-dispersed in deionized Milli-Q water to prepare an aqueous suspension. A dense suspension was prepared by mixing the particles at a concentration of $15 \, wt\%$ w.r.t. the total weight of the suspension. 
All rheological measurements were carried out at $25^{\circ}$C.
Since the experiments were performed at a temperature well below the volume phase transition temperature (VPTT) of PNIPAM particles, the microgel particles remain in their swollen state during the measurements~\cite{Wu_2018,Shibil_2023,Lanzalaco_2023}.

\subsection{Experimental setup}

Rheological experiments were carried out using a stress-controlled rheometer (MCR 702, Anton Paar, Graz, Austria) fitted with a sandblasted cone-plate geometry to reduce any wall slip. The cone has a diameter of 25 mm, a cone angle of $\approx 2^{\circ}$, and a truncation gap of $106~\mu\text{m}$. The temperature of the sample was maintained at $25^{\circ}$ using a Peltier-controlled bottom plate for all measurements.
To minimize solvent evaporation during the rheology experiments, we used a humidity chamber. Additionally, a thin layer of silicone oil (5 cSt, Sigma-Aldrich) was carefully applied at the sample-air interface.

\subsection*{Simulation details}

To explore the memory effects in an athermal solid via simulations, we study a model system: a dense, athermal, harmonic solid~\cite{Mandal_PRR_2021,parley2022}, which can successfully reproduce the crucial aspects of such systems. We perform simulations of a 50:50 bidisperse mixture
of soft disks of types $A$ and $B$, with diameters $D_A=D=2.0$
and $D_B=1.4D=2.8$ in reduced units. The particles interact through
a purely repulsive harmonic potential ~\cite{Durian_PRL_1995,Durian_PRE_1997,Hern_PRL_2002,Hern_PRE_2003,Hecke_JOP_2009,Acharya_PRL_2020},
\begin{equation}
    V_{ab}(r)=\frac{K_{ab}}{2}(D_{ab}-r)^2 H(D_{ab}-r),
\end{equation}
where $r=|\mathbf{r}_i-\mathbf{r}_j|$ is the center-to-center
distance between particles $i$ and $j$ of types $a$ and $b$,
respectively. The interaction diameter is $D_{ab}=R_a+R_b$,
where $R_a=D_a/2$ and $R_b=D_b/2$ are the particle radii.
The Heaviside function $H$ restricts the interaction to only overlapping
particles and sets it to zero when they don't overlap. We set the pair stiffnesses $K_{ab}$ such that
$K_{ab}D_{ab}^2=1$ in reduced units. All the simulations were performed in a two dimensional square box with periodic boundary conditions. The undeformed system contains $N_p=10^4$ particles with an area fraction
$\phi=0.996$. We prepare 32 initial configurations by randomly
placing equal numbers of the two particle types in the box and
minimizing the total potential energy at fixed box shape and area
using the conjugate-gradient algorithm.

We evolve the particles in LAMMPS ~\cite{Plimpton_1995fast} using overdamped Brownian dynamics.
We use a sufficiently low temperature that thermal fluctuations
are negligible and the relaxation is effectively athermal. In this
limit, the motion during relaxation is described by
\begin{equation}
    \zeta\,\frac{\mathrm{d}\mathbf{r}_i}{\mathrm{d}t}
    = \mathbf{F}_i,
\end{equation}
where $\mathbf{F}_i$ is the net interparticle force on particle $i$
and $\zeta$ is the translational drag coefficient, which is the same
for both species. Particle inertia is neglected, so the instantaneous
velocity is proportional to the net force.

Each strain step is imposed as an affine simple shear, followed by
relaxation at fixed strain. We impose each strain step by applying an affine shear to the periodic simulation cell. The tilted cell implements Lees–Edwards~\cite{lees1972computer} shear periodicity, and its shape is held fixed during subsequent relaxation. In the single-step protocol, we measure
the shear stress following the first strain increment. In the
two-step protocols, we apply a positive first increment
$\delta\gamma_1$, wait for a time $t_w$, and then apply a second
increment $\delta\gamma_2$. The second increment is positive in
the forward--forward (FF) protocol and negative in the
forward--reverse (FR) protocol. Both protocols use the same 32
initial configurations. We follow the relaxation for $10^4$
simulation-time units after the second step and average the shear
stress over the 32 independent realizations.

\bibliographystyle{apsrev4-2}
\bibliography{references}

\clearpage

\onecolumngrid

\begin{center}
    {\large\bfseries Supplementary Information for Kovacs memory without a peak in colloidal glass}
\end{center}

\vspace{1em}

\setcounter{secnumdepth}{1}
\setcounter{section}{0}
\renewcommand{\thesection}{S\arabic{section}}

\setcounter{figure}{0}
\renewcommand{\thefigure}{S\arabic{figure}}

\setcounter{table}{0}
\renewcommand{\thetable}{S\arabic{table}}

\setcounter{equation}{0}
\renewcommand{\theequation}{S\arabic{equation}}

\section{Stress evolution under FR and FF protocols (simulation):}
\begin{figure*}[h]
 \includegraphics[width=0.9\textwidth]{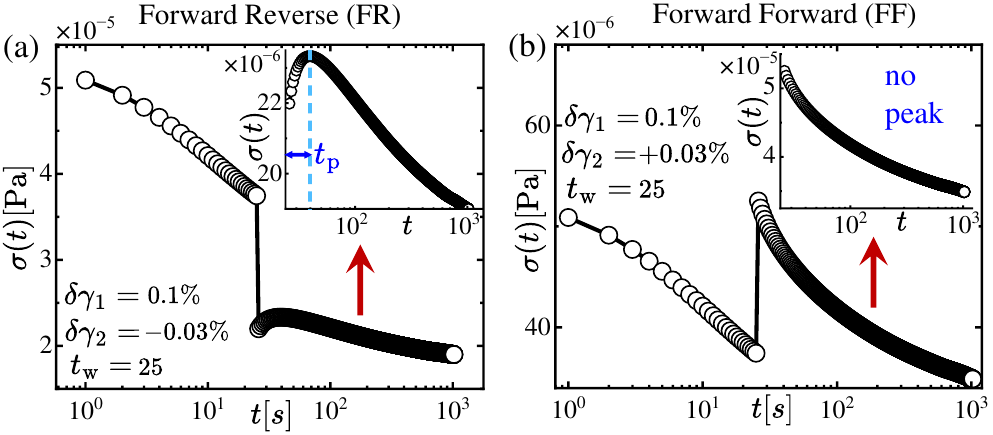}
 \centering
 \caption{ Shear stress ($\sigma(t)$) responses as a function of time for FR and FF protocols are shown in (a) and (b), respectively.  The perturbation parameters are listed in the figures. The insets display the responses only for $t \geq t_\mathrm{w}$.} 
 \label{fgr:stress_evolution_sim}
\end{figure*}

Representative time-dependent shear stress $\sigma(t)$ responses in the case of simulation are shown in Fig.~\ref{fgr:stress_evolution_sim}(a) for FR and Fig.~\ref{fgr:stress_evolution_sim}(b) for FF protocols. After the second interval, the response becomes non-monotonic for FR, whereas in the case of FF, $\sigma(t)$ decays monotonically.

\section{Dependence of $\tau^*$ on waiting times $t_\mathrm{w}$:}

\subsection{Experiments:}

\begin{figure*}[h]
 \includegraphics[width=1.0\textwidth]{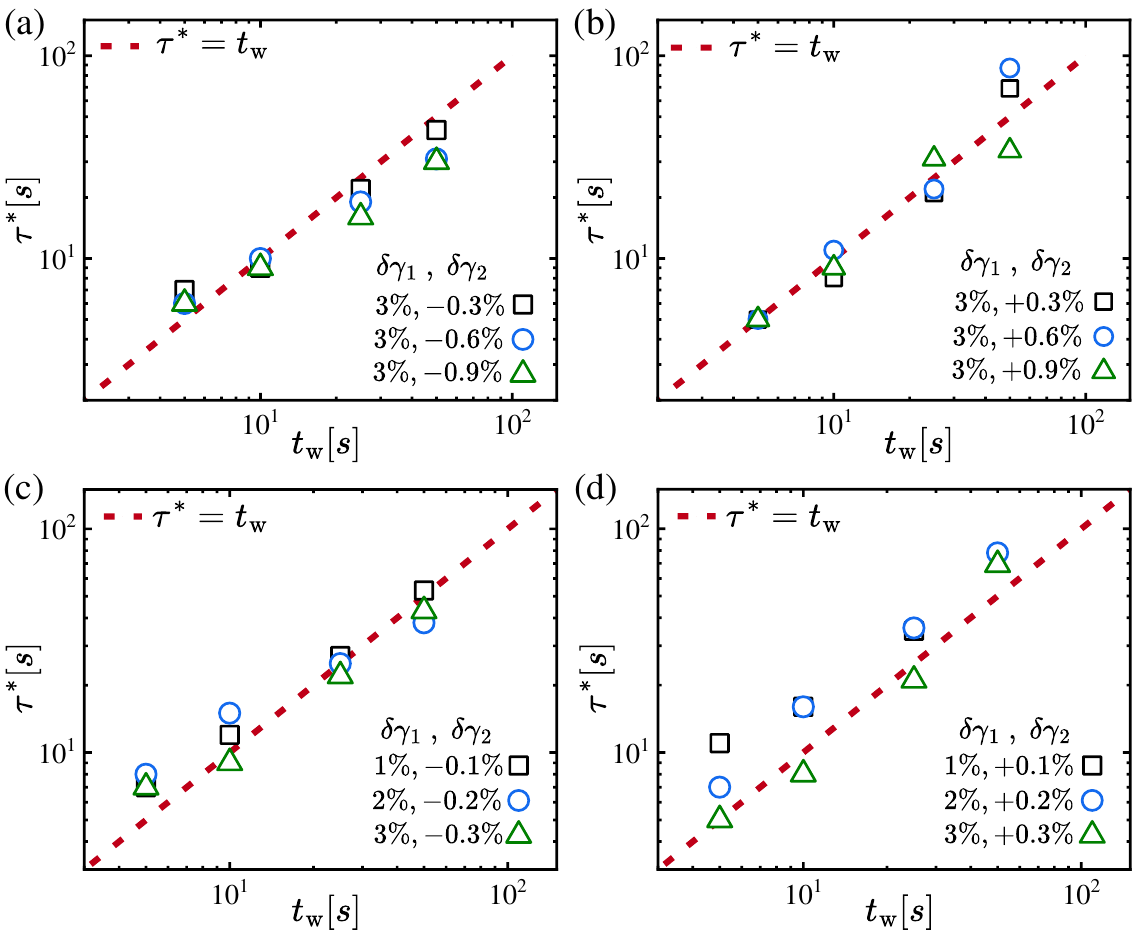}
 \centering
 \caption{For $\delta\gamma_1=3\%$, $\tau^*$ is plotted as a function of $t_\mathrm{w}$ for different values of $\delta\gamma_2$ in case of (a) FR and (b) FF protocols. Panels (c) and (d) show the dependence of $\tau^*$ on waiting times $t_\mathrm{w}$ for other combinations of $\delta\gamma_1$ and $\delta\gamma_2$,  obtained using FR and FF protocols, respectively. The perturbation parameters are listed in the respective figures. } 
 \label{fgr:memory_retrieval_exp}
\end{figure*}

The dependence of $\tau^*$, on the waiting times $t_\mathrm{w}$ for different values of $\delta\gamma_1$ and $\delta\gamma_2$ are shown in Fig.~\ref{fgr:memory_retrieval_exp}(a) - Fig.~\ref{fgr:memory_retrieval_exp}(d) for both the FR and FF protocols.

\begin{figure*}[h!]
 \includegraphics[width=1.0\textwidth]{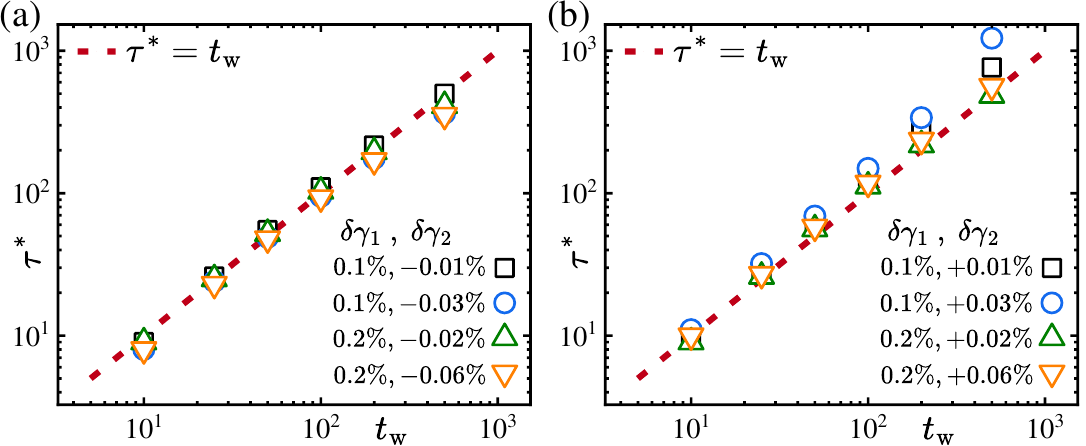}
 \centering
 \caption{$\tau^*$ is plotted as a function of $t_\mathrm{w}$ for different values of  $\delta\gamma_1$ and $\delta\gamma_2$ for (a) FR and (b) FF protocols. The perturbation parameters are listed in the respective figures.} 
 \label{fgr:memory_retrieval_sim}
\end{figure*}
\subsection{Simulations:}

In Fig.~\ref{fgr:memory_retrieval_sim}(a) - Fig.~\ref{fgr:memory_retrieval_sim}(b), we show the variation of $\tau^*$ on $t_\mathrm{w}$ in the case of simulations for the FR and FF protocols, respectively.

\begin{figure*}[h!]
 \includegraphics[width=1.0\textwidth]{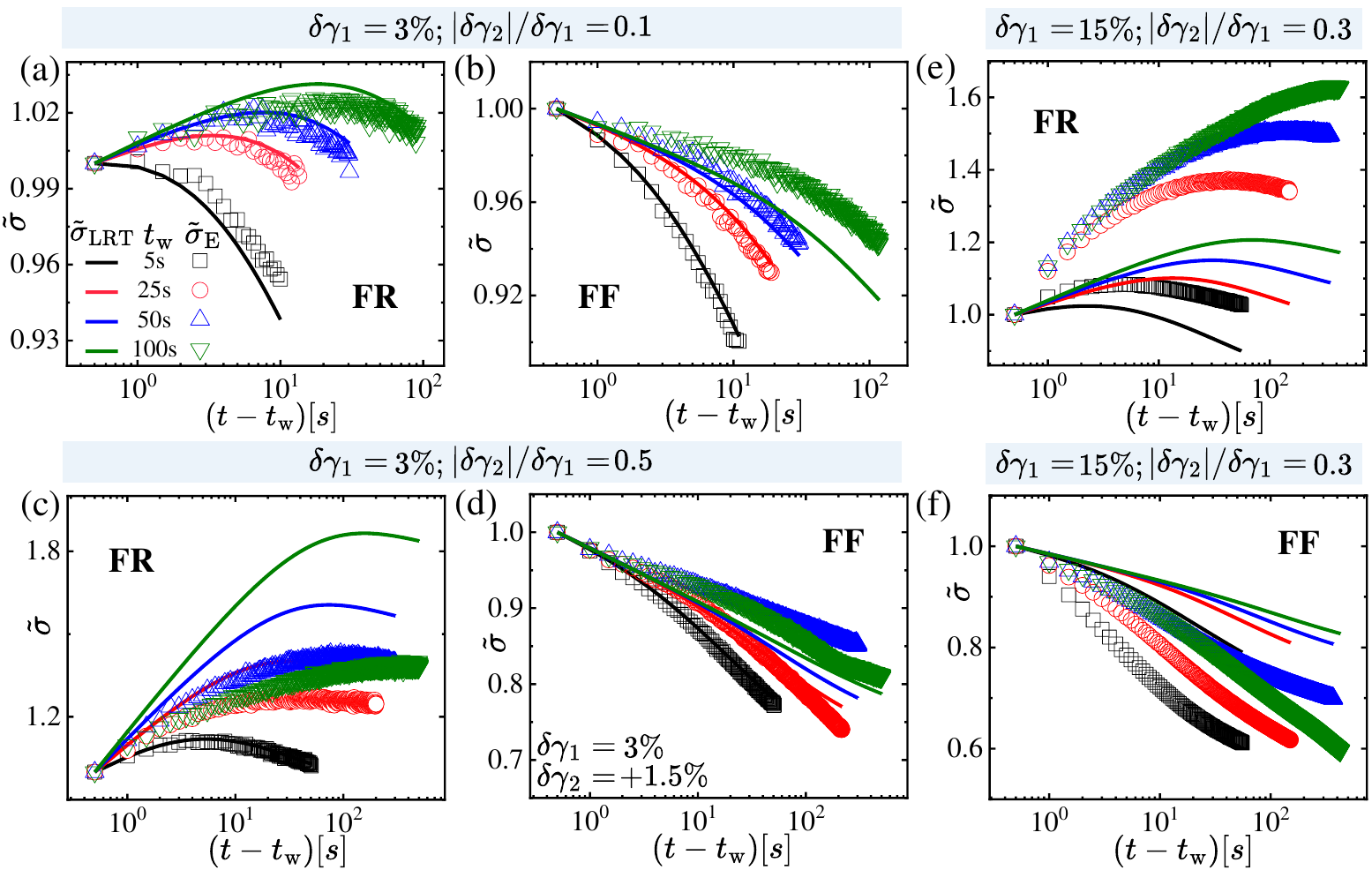}
 \centering
 \caption{The normalized stress response from experiments $\tilde{\sigma}_\mathrm{E}$ (symbols),  and from LRT prediction $\tilde{\sigma}_\mathrm{LRT}$ (solid lines) as a function of time are shown in (a) - (f). For $\delta\gamma_1=3\%$ and $|\delta\gamma_2|/\delta\gamma_1=0.1$, the responses under FR and FF protocols are shown in (a) and (b), respectively. For $\delta\gamma_1=3\%$ and $|\delta\gamma_2|/\delta\gamma_1=0.5$, the responses for FR and FF protocols are shown in (c) and (d), respectively. For $\delta\gamma_1=15\%$ and $|\delta\gamma_2|/\delta\gamma_1=0.3$, the responses for FR and FF protocols are shown in (e) and (f), respectively. } 
 \label{fgr:exp_LRT_raw}
\end{figure*}

\section {Comparison of the experimental responses with the LRT predicted responses at the second interval:}

To quantify the deviations from linear response theory (LRT), we compare the  normalized stress responses from experiments, $\tilde{\sigma}_\mathrm{E}$, with the corresponding responses predicted by LRT, $\tilde{\sigma}_{\mathrm{LRT}}$, for different deformation values ($\delta\gamma_1$ and $\delta\gamma_2$) and waiting times ($t_\mathrm{w}$). In all cases, the stress responses are normalized by the respective stress values measured immediately after the second interval. Figs.~\ref{fgr:exp_LRT_raw}(a) - (d) show the responses for a first-step deformation, $\delta\gamma_1=3\%$. In Fig.~\ref{fgr:exp_LRT_raw}(a) and Fig.~\ref{fgr:exp_LRT_raw}(b), the second-step perturbation is relatively small, with $|\delta\gamma_2|/\delta\gamma_1=0.1$. We find that the  responses computed from LRT show only small deviations from the experimental data for both the FR and FF protocols. In contrast, Fig.~\ref{fgr:exp_LRT_raw}(c) and Fig.~\ref{fgr:exp_LRT_raw}(d) correspond to a comparatively larger second-step perturbation, $|\delta\gamma_2|/\delta\gamma_1=0.5$. In this case, the deviations between the LRT predictions and the experimental responses become more pronounced for the FR protocol, whereas for the FF protocol we obtain a relatively better agreement. 
Fig.~\ref{fgr:exp_LRT_raw}(e) and Fig.~\ref{fgr:exp_LRT_raw}(f) show the responses for a larger first-step perturbation, $\delta\gamma_1=15\%$, with $|\delta\gamma_2|/\delta\gamma_1=0.3$. In this case, substantial deviations between the experimental responses and the corresponding LRT predictions are observed for both the FR and FF protocols.

\section {Mean absolute stress difference $\Delta\tilde{\sigma}$ for various $\delta\gamma_1$:}

\begin{figure*}[h!]
 \includegraphics[width=1.0\textwidth]{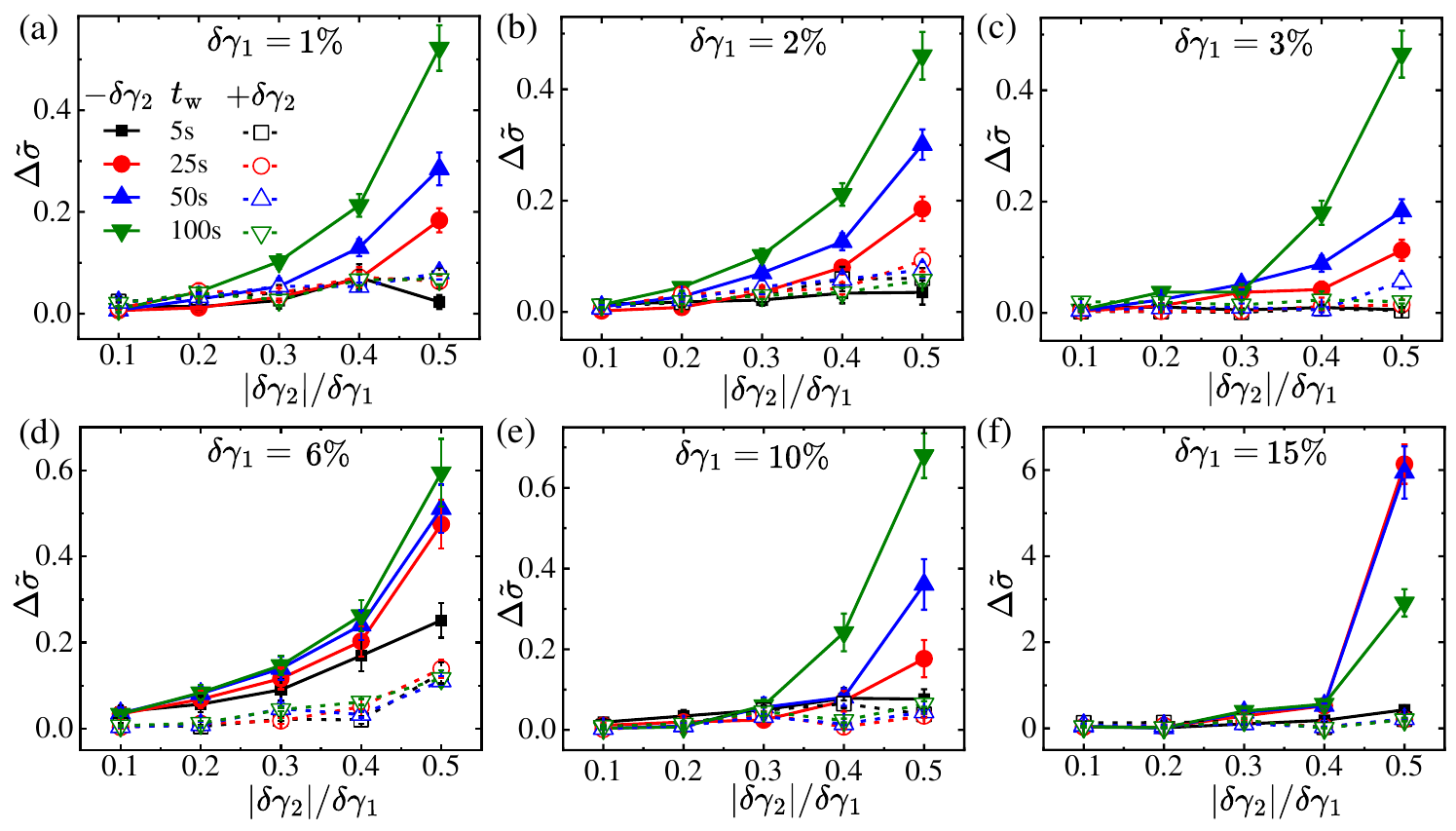}
 \centering
 \caption{Mean absolute deviations, $\Delta\tilde\sigma$, between the experimental data and the corresponding LRT predictions are shown in (a) - (f). Solid symbols correspond to the FR protocols and hollow symbols represent the data for the FF protocols. Panels (a) - (f) display $\Delta\tilde\sigma$ as a function of $|\delta\gamma_2|/\delta\gamma_1$ for progressively increasing values of $\delta\gamma_1$ indicated in the figure. In all panels, the error bars represent the standard deviation of $\Delta\tilde\sigma$.} 
 \label{fgr:asymmetry_response}
\end{figure*}

As shown in Fig.~\ref{fgr:exp_LRT_raw}, the responses from experiments, $\tilde{\sigma}_\mathrm{E}$, exhibit varying degrees of deviation from the corresponding responses predicted by linear response theory, $\tilde{\sigma}_{\mathrm{LRT}}$, depending on the perturbation amplitudes and protocols. To quantify these deviations, we calculate the mean absolute difference between the experimental and LRT-generated responses during the second interval,
$\Delta\tilde\sigma~ = ~\langle|\tilde\sigma_\mathrm{E}-\tilde\sigma_\mathrm{LRT}|\rangle$ (see the main text for details).
Fig.~\ref{fgr:asymmetry_response} summarizes the dependence of $\Delta\tilde{\sigma}$ on the relative strain amplitudes, $|\delta\gamma_2|/\delta\gamma_1$, for different $\delta\gamma_1$ obtained using the Forward-Reverse (FR) and Forward-Forward (FF) protocols.

\end{document}